\documentclass[aip,pre,reprint]{revtex4-1}
\usepackage{graphicx}
\usepackage{amsmath}
\usepackage{amssymb} 
\usepackage[usenames, dvipsnames]{color}

\begin{document}

\title{Electrolyte-mediated interaction between charged surfaces at constant electrolyte chemical potential: Effects of surface dielectric constant and reservoir salt concentration}

\author{Alexandre P. dos Santos}
\email{alexandre.pereira@ufrgs.br}
\affiliation{Instituto de F\'isica, Universidade Federal do Rio Grande do Sul, Caixa Postal 15051, CEP 91501-970, Porto Alegre, RS, Brazil.}

\author{Xianfeng He}
\email{xianfeh96@zedat.fu-berlin.de}
\affiliation{Fachbereich Physik, Freie Universit\"at Berlin - 14195 Berlin, Germany.}

\author{Roland R. Netz}
\email{rnetz@physik.fu-berlin.de}
\affiliation{Fachbereich Physik, Freie Universit\"at Berlin - 14195 Berlin, Germany.}

\begin{abstract}

We investigate electrolyte-mediated interactions between equally charged dielectric surfaces using grand canonical Monte Carlo simulations of the primitive model. For prescribed ionic chemical potential, we examine how equivalent reservoir salt concentration and dielectric contrast influence ionic distributions and the resulting surface–surface pressure. Our results show that, for low-dielectric surfaces ($\varepsilon_\mathrm{sur}=4$), the number of cations and anions within the confining region is significantly reduced compared to surfaces whose dielectric constant matches that of the electrolyte. Despite this reduction, the surface–surface pressure is significantly enhanced. 
The low-dielectric surface model achieves quantitative agreement with experimental measurements on silica surfaces using reasonable surface charge densities, well predicted by discrete charge-regulation theory, highlighting the crucial role of surface-dielectric properties in confined electrolyte systems.

\end{abstract}
 
\maketitle

\section{Introduction}

Electrolytes confined between charged surfaces exhibit a rich variety of interaction phenomena that are central to colloidal science, electrochemistry, and soft condensed matter physics. Understanding the effective interactions mediated by ions in such environments is essential for interpreting experiments involving surface forces, stability of colloidal suspensions, and the behavior of charged interfaces in aqueous systems~\cite{doi:10.1126/science.1242477,doi:10.1021/acs.langmuir.6b01727,doi:10.1021/acs.langmuir.8b03474,Lebovka2014,10.1063/1.3656763,doi:10.1021/acs.jpcb.5b10105,C8SM00571K,doi:10.1021/acs.jpcb.6b01392,SMITH2020102078,doi:10.1073/pnas.1713168114,doi:10.1021/acs.biomac.9b00374,doi:10.1021/acs.jpcb.8b12246,10.1063/1.4751482,PhysRevResearch.2.023315,PhysRevLett.106.167801,doi:10.1021/acsnano.2c12668,https://doi.org/10.1002/cssc.202201955,ARFAN2024124527,PhysRevLett.122.248005,doi:10.1073/pnas.1504919112,Dobnikar_2003,Dobnikar_2006,doi:10.1021/la3005008,PhysRevE.96.062610}. A particularly important observable is the force between charged surfaces immersed in an electrolyte, which reflects a subtle balance between electrostatic interactions, effects of surface polarization, surface charge regulation, confinement effects, and solvent properties.

At low to moderate salt concentrations and large surface separations, the interaction between like-charged surfaces is often well described by classical mean-field theories, such as DLVO theory~\cite{DeLa41,VeOb55}. However, this description becomes increasingly inadequate for multivalent ions, under strong confinement, high ionic strength, or when dielectric inhomogeneities are present~\cite{MoreiraNetz2002,10.1021/la503813d}. In particular, the dielectric mismatch between the confining surfaces and the electrolyte solution gives rise to image-charge effects, which are missed by mean-field approaches and can significantly alter ionic distributions and the resulting interaction forces~\cite{tyagi2010,limmer2013,arnold2013,merlet2014,jing2015,alexandre2021,bomba2021}. Despite their importance, such dielectric effects are frequently neglected or treated approximately in theoretical and simulation studies.

Experimental techniques such as the surface force apparatus (SFA) provide high-resolution measurements of forces between charged surfaces in electrolyte solutions, offering a stringent benchmark for theoretical models~\cite{Israelachvili_2010,Hayler_2024}. A persistent challenge has been to reconcile theoretical predictions with experimental data using physically realistic parameters, especially surface charge densities. Surface charges are typically determined by fitting the measured forces to non-linear Poisson–Boltzmann~(PB) theory~\cite{doi:10.1073/pnas.95.22.12961,colloids6020023,10.1021/j150555a007}. This comparison can lead to inaccurate charge density estimates, especially at higher ionic strengths.
Surface dielectric mismatch effects are entirely neglected by PB theory and may be inadvertently masked by compensating errors arising from an incorrect fit of the surface charge density.

In this work, we address this issue by investigating electrolyte-mediated interactions between charged dielectric surfaces using grand canonical Monte Carlo simulations of the primitive model, which effectively model a confined electrolyte in equilibrium with a salt reservoir, which is the experimentally relevant scenario. This approach allows for a consistent treatment of the ionic exchange with the bulk, ensuring that the confined system is properly modeled at experimentally relevant conditions. Importantly, we explicitly account for dielectric contrast at the confining interfaces, enabling us to capture surface dielectric effects at a microscopic level.

To establish a direct connection with SFA experiments, we compute the pressure between planar surfaces and employ the Derjaguin approximation to obtain the corresponding force between a planar surface and a sphere. This combined framework allows for a quantitative comparison between simulation results and experimental measurements. We show that incorporating a low surface dielectric constant is essential to accurately reproduce experimental force profiles using surface charge densities in accordance with charge densities predicted by discrete charge-regulation theory~\cite{Netzcondmat2003,BOROUDJERDI2005129}.
Our results highlight the critical role of dielectric effects in confined electrolytes and demonstrate that proper treatment of the surface dielectric constant, together with a thermodynamically consistent description of the electrolyte reservoir and surface-charge regulation, is necessary for realistic modeling of surface interactions. These findings provide important insights into the interpretation of SFA experiments and contribute to a more comprehensive understanding of electrostatic interactions in complex interfacial systems.

In the next Section, the method developed for bulk simulations is shown. In Section III, the simulation methodology for confined systems is described and in Section IV the Poisson-Boltzmann model. The results and conclusions are presented in Sections V and VI, respectively.

\section{Bulk Simulations}\label{sec:bulkP}

The relationship between ion chemical potential and salt concentration is important because it is a direct measure of non-ideality. We consider the primitive model in which the ions are modeled as charges with an effective diameter $d$, while the solvent is treated as a structureless medium characterized by a uniform relative dielectric constant $\varepsilon_{\mathrm{r}}(\mathrm{c_r})$, which depends on the reservoir salt concentration $\mathrm{c_r}$. The number of positive ($\mathrm{qe}$) and negative ($-\mathrm{qe}$) ions are $N_\mathrm{p}$ and $N_\mathrm{n}$, respectively, where $\mathrm{q}$ is the ionic valency and $\mathrm{e}$ is the elementary charge. All ions are confined to a cubic simulation box with lateral size $L_{\mathrm{r}}=100$\AA. Periodic boundary conditions are applied in all directions, corresponding to an infinitely replicated system.
The total electrostatic energy is
\begin{equation}
U_{\mathrm{ele}}=\frac{\mathrm{e}^2}{8\pi\varepsilon_{\mathrm{r}}(\mathrm{c_r})\varepsilon_\mathrm{0}}\sum_{{\bf n}=-\infty}^\infty\sum_{i=1}^{N}\sum_{j=1}^{N} \frac{\mathrm{q_i} \mathrm{q_j}}{|{\bf r}_{\mathrm{i}}-{\bf r}_{\mathrm{j}}-{\bf n}L_r|} \ ,
\end{equation}
where $\varepsilon_\mathrm{0}$ is the vacuum permittivity, $\mathrm{q_i}=+1$ and $\mathrm{q_i}=-1$ for positive and negative monovalent ions, respectively, $N=N_\mathrm{p}+N_\mathrm{n}$, ${\bf r}_{\mathrm{i}}$ is the position of ion $i$ inside the simulation box and ${\bf n}=(n_x,n_y,n_z)$ is an integer vector.
The relative dielectric constant $\varepsilon_{\mathrm{r}}$ depends on the salt concentration in the reservoir $\mathrm{c_r}$, and is modeled by the Gavish and Promislow expression~\cite{GaPr16},
\begin{equation}
\varepsilon_{\mathrm{r}}(\mathrm{c_r})=\varepsilon_\mathrm{w}-\left[\dfrac{(\varepsilon_\mathrm{w}-\varepsilon_\mathrm{ms})^2}{3\alpha_\mathrm{p} \mathrm{c_r}}-\dfrac{(\varepsilon_\mathrm{w}-\varepsilon_\mathrm{ms})}{\tanh{(\dfrac{3\alpha_\mathrm{p} \mathrm{c_r}}{\varepsilon_\mathrm{w}-\varepsilon_\mathrm{ms}})}}\right] \ ,
\label{gavish}
\end{equation}
where $\varepsilon_\mathrm{w}=78.54$ is the relative dielectric constant of water, $\alpha_\mathrm{p}$ is the excess ionic polarizability per ion pair in the infinitely diluted limit, obtained from experiments, and $\varepsilon_\mathrm{ms}$ is the relative dielectric constant of the molten salt, optimized to account for experimental data~\cite{consistent}.
The Ewald sum is used to calculate the energy for the infinitely replicated system~\cite{allen}.

To account for steric ion-ion interactions, we employ the Weeks–Chandler–Andersen (WCA) potential. The total WCA energy is given by
\begin{eqnarray}
U_{\mathrm{wca}} =  \sum_{i=1}^{N-1} \sum_{j=i+1}^{N} \Theta(r_{\mathrm{ij}}-r_{cut}) \bigg( 4 \epsilon_{\mathrm{wca}} \bigg[ \bigg( \dfrac{d}{r_{\mathrm{ij}}} \bigg)^{12} \nonumber \\ 
- \bigg( \dfrac{d}{r_{\mathrm{ij}}} \bigg)^{6} \bigg] + \epsilon_{\mathrm{wca}} \bigg) \ ,
\end{eqnarray}
where $\epsilon_{\mathrm{wca}}=5 k_BT$, $k_B$ is the Boltzmann constant, $T$ is the room temperature, $\Theta(x)$ is the Heaviside function, and $r_{cut}=2^{1/6}d$.

In the $\mu$VT ensemble, the system is in contact with an electrolyte solution reservoir of relative uniform dielectric constant $\varepsilon_{\mathrm{r}}(c_r)$ and fugacity $z_\mathrm{f}=z_\mathrm{+}z_\mathrm{-}$, where $z_\pm=e^{\beta \mu_\pm}/d^3$, $\mu_\pm$ are the configurational ionic chemical potentials (excluding the single ion solvation chemical potential which will be added later to compare with experiments) and $\beta=1/k_BT$.
The total number of particles fluctuates as controlled by the reservoir fugacity, while keeping electroneutrality by insertion and removal of ionic pairs. 
The probability of an ionic pair addition is
\begin{eqnarray}
P_a = \text{min}\bigg[1,\text{exp}\bigg(-\beta \Delta U + \\ \nonumber 
\ln{(V z_\pm)^2} - \ln{((N_\mathrm{p}+1)(N_\mathrm{n}+1))}\bigg)\bigg] \ ,
\end{eqnarray}
while for an ionic pair removal it is
\begin{eqnarray}
P_s = \text{min}\bigg[1,\text{exp}\bigg(-\beta \Delta U - \\ \nonumber 
\ln{(V z_\pm)^2} + \ln{(N_\mathrm{p} N_\mathrm{n})}\bigg)\bigg] \ ,
\end{eqnarray}
where $\Delta U=\Delta U_{\mathrm{ele}}+\Delta U_{\mathrm{wca}}$ is the change in total energy due to addition/removal and $V$ is the volume accessible to ions.

\begin{figure}[t]
\includegraphics[scale=0.36]{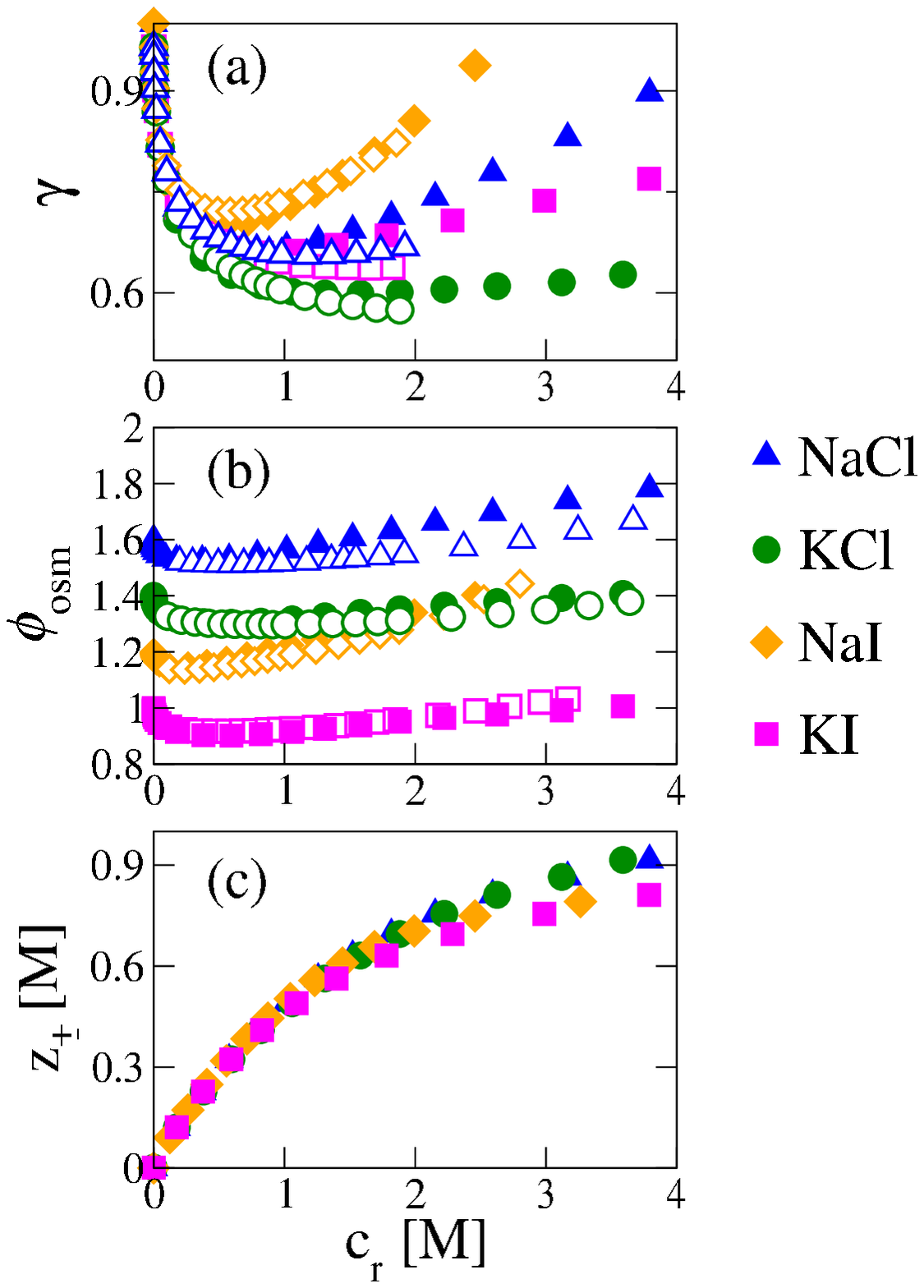}
\caption{(a) Activity coefficient as a function of concentration for NaCl, KCl, NaI and KI, obtained through Eq.~\eqref{eq:chempot}; open symbols represent experimental data~\cite{10.1063/1.3253108} while full symbols represent the results obtained from MC simulations. (b) Osmotic coefficient as a function of concentration, obtained from MC simulations through Eq.~\eqref{eq:osm} (full symbols); open symbols represent experimental data~\cite{RoSt49}. The profiles for KI, NaI, KCl and NaCl are displaced vertically by $0, 0.2, 0.4$ and $0.6$, respectively, for visual clarity. (c) Fugacity as a function of electrolyte concentration from MC simulations.}
\label{fig:fug_pres}
\end{figure}

The activity coefficient, $\gamma$, which will be compared with experiments, is related to the total ionic chemical potential through
\begin{equation}\label{eq:chempot}
\mu_\pm(c_r)+\mu_B(c_r)=k_BT \ln{(d^3 c_r\gamma)} \ ,
\end{equation}
where the solvation contribution, described by Born theory, is
\begin{eqnarray}
\mu_B(c_r) = \frac{e^2}{4\pi \varepsilon_\mathrm{0} a_{B}} \bigg(\frac{1}{\varepsilon_\mathrm{r}(\mathrm{c_r})}-\frac{1}{\varepsilon_\mathrm{w}}\bigg) \ ,
\end{eqnarray}
where $a_{B}$ is the mean ionic Born diameter which is obtained from experimental data for the solvation free energy in the infinite-dilution limit.
The effective ionic diameter parameter, $d$, was optimized to reproduce experimental electrolyte activity coefficients~\cite{consistent}. In Tab.~\ref{tab:parameters} the parameters previously obtained by fitting to experimental data of activity coefficients for different salts are shown~\cite{consistent}. In the present model we use the same parameters, which reproduce nicely the experimental data in Fig.~\ref{fig:fug_pres}(a),
\begin{table}[h]
\begin{tabular}{c|c|c|c|c}
Salt   & $d$ [nm] & $\varepsilon_\mathrm{ms}$  & $\alpha_\mathrm{p}$ [M$^{-1}$] &  $a_B$ [nm] \\
        \hline
        \text{NaCl}   &   0.249  & 27.9                               & -11.59           &     0.369      \\
        \text{KCl}    &   0.23  & 35                                  & -10.02           &     0.406      \\
        \text{NaI}    &   0.27  & 18.3                                & -14.58            &       0.392         \\
        \text{KI}     &   0.25  & 30.5                                & -14.69             &       0.433         \\
        \text{NaF}    &   0.17  & 22.4                                & -11.9              &       0.340         \\
        \text{KF}     &   0.24  & 22.4                                & -12                &       0.371         \\
        \end{tabular}
        \caption{Parameters used for electrolytes, taken from Ref.~\cite{consistent}.}
    \label{tab:parameters}
\end{table}
where the activity coefficients as a function of concentration for NaCl, KCl, NaI and KI, obtained from simulations (through Eq.~\eqref{eq:chempot}), are represented by full symbols while the  open symbols represent the experimental results. The osmotic coefficient, $\phi_\mathrm{osm}=\mathrm{P}/\mathrm{P_{ideal}}$, is obtained using the thermodynamic relation between activity and osmotic coefficients~\cite{callen}
\begin{equation}\label{eq:osm}
    \phi_{osm}=1+\frac{1}{\mathrm{c_r}}\int_0^{\mathrm{c_r}}c\frac{\partial \ln{\gamma}}{\partial c}dc \ ,
\end{equation}
and compared with experimental data in Fig.~\ref{fig:fug_pres}(b).
The agreement between theoretical and experimental results for osmotic coefficients is equally good as observed for activity coefficients. The fugacity as a function of concentration is also shown in Fig.~\ref{fig:fug_pres}(c).


\section{Simulations of electrolytes in between planar charged dielectric surfaces}

\begin{figure}[t]
\includegraphics[scale=0.45]{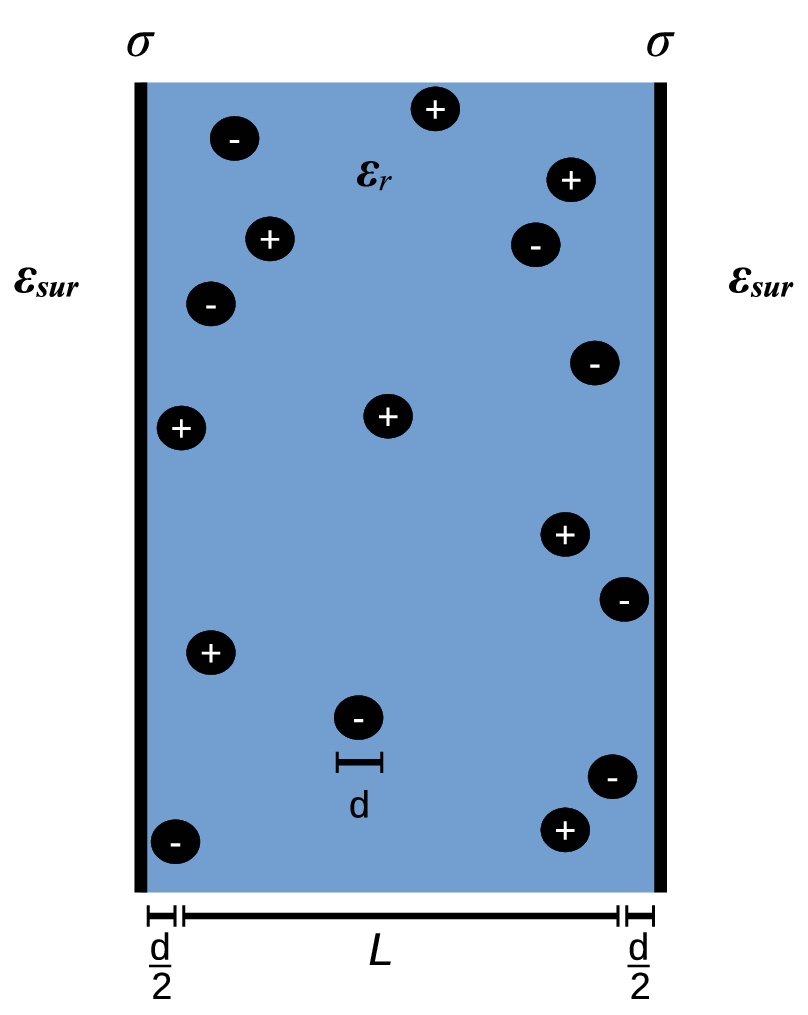}
\caption{Illustration of the confined electrolyte system. The volume accessible to the ion centers is $V=L_{\mathrm{xy}}L$.}
\label{fig:figsystem}
\end{figure}

We now consider an electrolyte solution confined between negatively charged dielectric surfaces. The equally charged planar surfaces, with charge density $\sigma$, are located at $z=0$ and $z=L+d$, see Fig.~\ref{fig:figsystem}.
In addition to the dissociated salt ions, $N_\mathrm{c}$ positive counterions are present between the surfaces. In order to preserve charge neutrality, the lateral size of the rectangular simulation box is $L_\mathrm{xy}=\sqrt{e N_\mathrm{c}/2|\sigma|}$, while $L_\mathrm{z}=2 L_\mathrm{xy}$. Note that $L_\mathrm{z}>L/2$ in order to maintain a minimal vacuum region along $z-$ direction. This is relevant in order to take into account the electrostatic interactions using the Ewald summation with correction~\cite{DoGi16}. The relative dielectric constant in the region between the surfaces is taken to be the same as in the reservoir and depends on the reservoir concentration, $\varepsilon_{\mathrm{r}}(\mathrm{c_r})$, according to Eq.~\eqref{gavish}, while the constant of the confining material is chosen to be $\varepsilon_\mathrm{sur}=4$, when mimicking low-dielectric surfaces, and  $\varepsilon_{\mathrm{sur}}(\mathrm{c_r})=\varepsilon_{\mathrm{r}}(\mathrm{c_r})$ for dielectric-matched surfaces. The proper boundary conditions are maintained using the method developed with periodic Green's functions~\cite{DoGi17}. 
In summary, we solve the Poisson equation
\begin{equation}
\nabla^2 G({\bf r},{\bf r}_i)=-\frac{4\pi \mathrm{q_i}}{\varepsilon_{\mathrm{r}}}\sum_{{\bf m}=-\infty}^{\infty}\delta ({\bf r}-{\bf r}_i+{\bf m}L_{\mathrm{xy}})
\end{equation}
for a charge $\mathrm{q_i}$ located at position ${\bf r}_i$ replicated infinitely in $\mathrm{x}$ and $\mathrm{y}$ directions, where ${\bf m}=(m_x,m_y)$ is an integer vector.
Defining a Green function periodic
in $\mathrm{x}$ and $\mathrm{y}$ directions and considering the dielectric jump at $z=0$ and $z=L$, we obtain the electrostatic energy for a system with $N$ charged particles, $U_{\mathrm{ele}}=U_{\mathrm{mEw}}+U_\mathrm{d}$, where $U_{\mathrm{mEw}}$ is the electrostatic energy with correction for slab geometry for dielectric-matched systems~\cite{DoGi16}, while the dielectric contribution $U_d$ is given by
\begin{eqnarray}
U_d&=&\frac{\pi}{\varepsilon_{\mathrm{r}} L_{\mathrm{xy}^2}}\sum_{{\bf m}'}^{\infty}\frac{\gamma}{k[1-\gamma^2 \exp{(-2kL)}]}\bigg\{
f_1({\bf m})^2+ \nonumber \\
& & f_2({\bf m})^2 + \exp{(-2kL)}[f_3({\bf m})^2+f_4({\bf m})^2] +\\
& & 2\gamma\exp{(-2kL)}[f_1({\bf m})f_3({\bf m})+f_2({\bf m})f_4({\bf m})]\bigg\} \, \nonumber
\end{eqnarray}
where the prime symbol excludes the term ${\bf m}=(0,0)$ from the summation. The dielectric contrast is $\gamma=(\varepsilon_{\mathrm{r}}-\varepsilon_\mathrm{sur})/(\varepsilon_{\mathrm{r}}+\varepsilon_\mathrm{sur})$, while $k=2\pi|{\bf m}|/L_{\mathrm{xy}}$. The functions are given by
\begin{eqnarray}
f_1({\bf m})&=&\sum_{i=1}^{N}q_i\cos{[\frac{2\pi}{L_{\mathrm{xy}}}(m_x x_i+m_y y_i)]}\exp{(-kz_i)} \ , \nonumber \\
f_2({\bf m})&=&\sum_{i=1}^{N}q_i\sin{[\frac{2\pi}{L_{\mathrm{xy}}}(m_x x_i+m_y y_i)]}\exp{(-kz_i)} \ , \nonumber \\
f_3({\bf m})&=&\sum_{i=1}^{N}q_i\cos{[\frac{2\pi}{L_{\mathrm{xy}}}(m_x x_i+m_y y_i)]}\exp{(kz_i)} \ , \nonumber \\
f_4({\bf m})&=&\sum_{i=1}^{N}q_i\sin{[\frac{2\pi}{L_{\mathrm{xy}}}(m_x x_i+m_y y_i)]}\exp{(kz_i)} \ . \nonumber
\end{eqnarray}
The functions can be easily updated during the MC simulation.


\begin{figure}[h]
\includegraphics[scale=0.33]{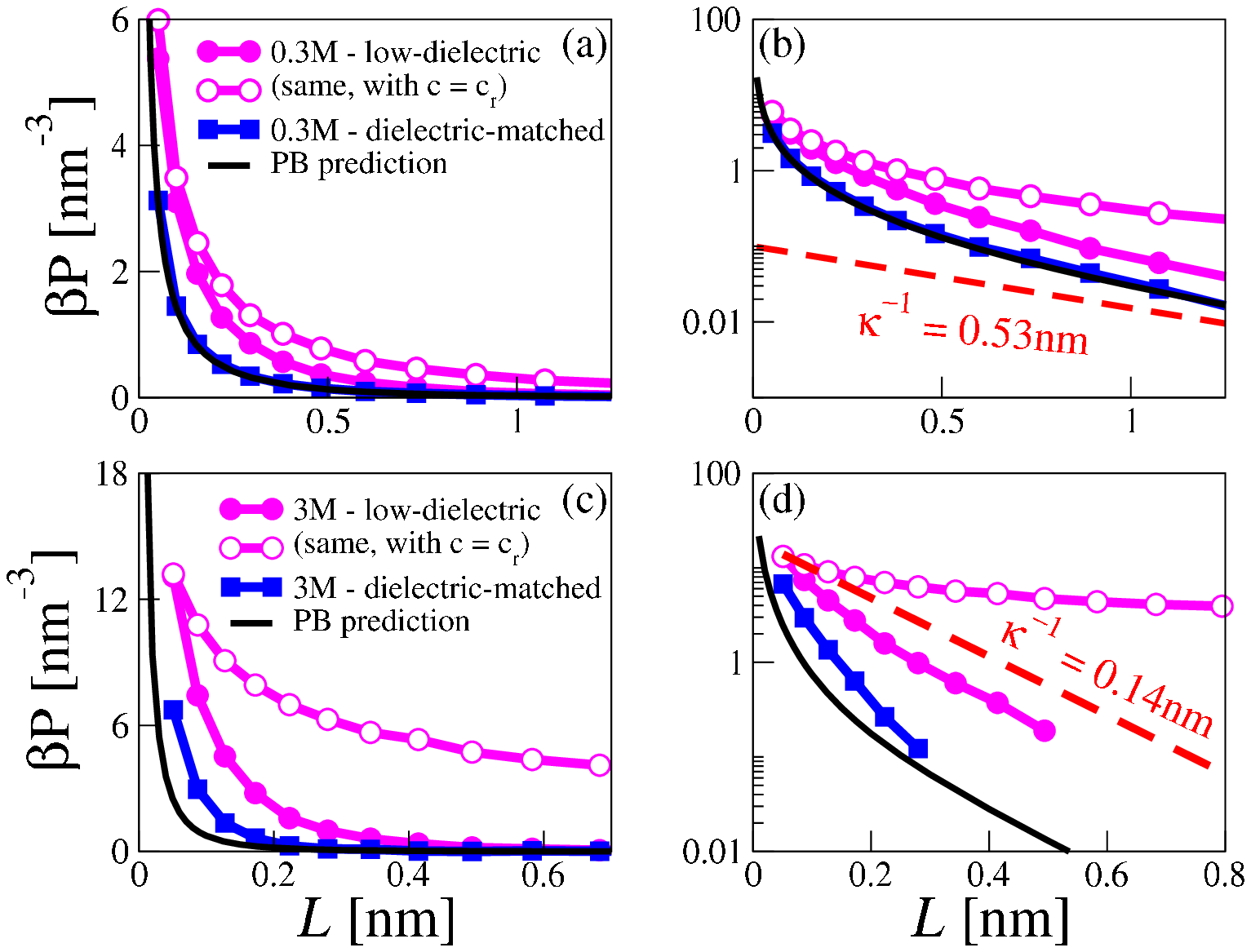}
\caption{Average net pressure between two confining charged surfaces for two reservoir salt concentrations (a) $\mathrm{c_r}=0.3$M and (c) $\mathrm{c_r}=3$M. (b) and (d) present the pressure on a log-linear scale including single-exponential decay according to the DH screening length $\kappa_r$
(red broken line). The surface charge density is $\sigma=-0.088~$e$/$nm$^2$ for $\mathrm{c_r}=0.3$M and $\sigma=-0.25~$e$/$nm$^2$ for $\mathrm{c_r}=3$M. These values are fitted in order to obtain the best comparison with SFA experimental data, as discussed later in the text. A higher charge density is used for higher salt concentration because of the stronger screening that favours deprotonation of silanol groups. The open symbols represent the low-dielectric case with ion-pair concentration $\mathrm{c_{pair}}=\mathrm{c_r}$ for all separations. The black solid line is the PB prediction.}
\label{fig:datall_pres}
\end{figure}
\begin{figure}[h]
\includegraphics[scale=0.33]{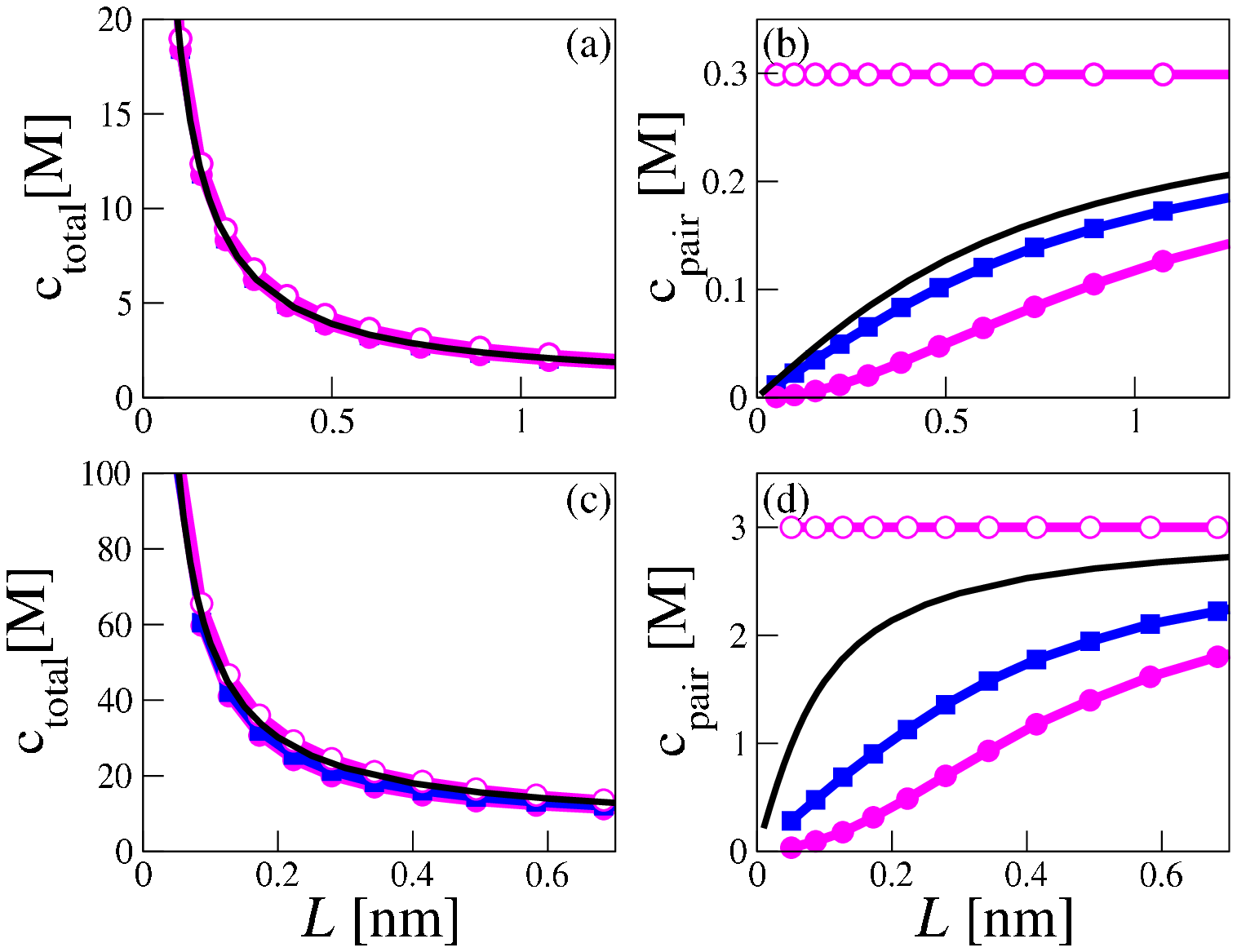}
\caption{Average total ion concentration $\mathrm{c_{total}}$ in the confined region for two reservoir salt concentrations (a) $\mathrm{c_r}=0.3$M and (c) $\mathrm{c_r}=3$M. Corresponding average ion-pair concentration $\mathrm{c_{pair}}$ (not including the neutralizing counterions) in the confined region for two reservoir salt concentrations (b) $\mathrm{c_r}=0.3$M and (d) $\mathrm{c_r}=3$M. Symbols and line styles follow the notation used in Fig.~\ref{fig:datall_pres}.}
\label{fig:datall_conc}
\end{figure}


\section{Poisson-Boltzmann Theory}
Consider an electrolyte solution immersed in a medium with uniform dielectric constant $\varepsilon_{\mathrm{r}}(\mathrm{c_r})$ confined between equally charged surfaces with charge density $\sigma$ separated by the contact distance $L$. The system is in contact with an electrolyte reservoir with concentration $\mathrm{c_r}$. The cationic and anionic concentrations can be expressed on the mean-field level by~\cite{tamashiro}
\begin{equation}
    \rho_{\pm}(z)=\mathrm{c_r}e^{\mp\beta \mathrm{e} \psi_D\mp\beta \mathrm{e}\phi(z)} \ ,
\end{equation}
where $\psi_D$ is the Donnan potential while $\phi(z)$ is the laterally averaged electrostatic potential at distance $z$ from the charged surface located at $z=0$. The Poisson-Boltzmann~(PB) mean-field equation reads
\begin{equation}
    -\frac{\varepsilon_\mathrm{r}(\mathrm{c_r})}{\mathrm{e}}\nabla^2\phi(z)=\frac{\sigma}{\mathrm{e}}\delta(z)+\rho_+(z)-\rho_-(z) \ .
\end{equation}
Integrating and using the divergence theorem leads to
\begin{equation}\label{eq:pb}
    \frac{\varepsilon_\mathrm{r}(\mathrm{c_r})}{\mathrm{e}} E(z)=\frac{\sigma}{\mathrm{e}}+\int_0^z dz'\rho_{+}(z')-\int_0^z dz'\rho_{-}(z') \ .
\end{equation}
The electro-neutrality condition, $\frac{\varepsilon_\mathrm{r}(\mathrm{c_r})}{\mathrm{e}} E(L)=-\frac{\sigma}{\mathrm{e}}$, gives us
\begin{equation}
    \eta_+(L)e^{-\beta \mathrm{e} \psi_D}-\eta_-(L)e^{+\beta \mathrm{e} \psi_D}=-\frac{2\sigma}{\mathrm{e}\mathrm{c_r}} \ ,
\end{equation}
where $\eta_{\pm}(z)=\int_0^z dz' e^{\mp\beta \mathrm{e}\phi(z')}$.
The quadratic equation is solved for $\psi_D$ and inserted into Eq.~\eqref{eq:pb}. The electric field is solved iteratively using the relation $\phi(z)=-\int_{0}^{z}dz'E(z')$.
The PB pressure is calculated by subtracting the ideal reservoir pressure
\begin{equation}
    P=\rho_+(L/2)+\rho_-(L/2)-2 \mathrm{c_r} \ .
\end{equation}

\section{Results}

The pressure on the surfaces is calculated using the method of Guldbrand~\textit{et al.}~\cite{GuJo84,DoNe18} and the net pressure, $P$, is obtained by subtracting the bulk pressure, the pressure at large separation.
In the method proposed by Guldbrand~\textit{et al.}~\cite{GuJo84,DoNe18}, the pressure between two planar surfaces is evaluated at the midplane by combining the electrostatic and Lennard-Jones contributions with the entropic contribution associated with the local ionic density.
The results for NaCl with reservoir concentration $\mathrm{c_r}=0.3$M (which corresponds to $z_{\pm}=0.185$M, see Fig.~\ref{fig:fug_pres}(c)) are shown in Fig.~\ref{fig:datall_pres}(a), for two cases, with low-dielectric surfaces (dielectric jump, $\varepsilon_\mathrm{sur}=4$) and dielectric-matched surfaces ($\varepsilon_\mathrm{sur}=\varepsilon_{\mathrm{r}}$). The surface charge density is $\sigma=-0.088$e$/$nm$^2$.
The result is compared with the PB solution (black solid line), showing excellent agreement with the dielectric-matched MC simulation, see Fig.~\ref{fig:datall_pres}(a). It can be observed that PB does not reproduce simulation results for the low-dielectric case, sub-estimating the pressure obtained from MC which is increased because of image charges.
Note that the concentration of salt in the confined region depends on the separation $L$; see Fig.~\ref{fig:datall_conc}(a) and (b). For very large separations, the ionic pair concentration $\mathrm{c_pair}=N/V$ approaches the bulk reservoir concentration, and decreases as the separation is reduced. The effect is more pronounced for the low-dielectric case due to the higher ionic cost to polarize the surfaces, see magenta curve. The same effect can be observed for a much higher salt concentration, $\mathrm{c_r}=3$M ($z_\pm=0.848$M), see Fig.~\ref{fig:datall_pres}(c), where the charge density is $\sigma=-0.25$e$/$nm$^2$. Again, we observe for the low-dielectric surface that even with a lower ionic pair concentration $\mathrm{c_pair}$ between the surfaces than for the dielectric-matched surfaces, Fig.~\ref{fig:datall_conc}(d), the pressure increases. The PB prediction fails for both dielectric scenarios.
It is interesting to observe that for a reservoir concentration of $\mathrm{c_r}=3$M the ionic-pair concentration $\mathrm{c_pair}$ in planar confinement, in Fig.\ref{fig:datall_conc}(d), is reduced with respect to the reservoir concentration for surface separation that are much larger than the reservoir screening length of $\mathrm{\kappa_r}^{-1}=1/\sqrt{8\pi \mathrm{l_B} \mathrm{c_r}}=0.14~$nm, which is a self-regulation effect and due to the fact that the salt concentration in confinement is reduced (the Bjerrum length is $\mathrm{l_B}=\beta\mathrm{e}^2/4\pi\varepsilon_{\mathrm{r}}(\mathrm{c_r})\varepsilon_\mathrm{0}$).
For comparison, we show the pressure obtained for the low-dielectric case when the ion-pair concentration is taken to be the same as in the reservoir in the confined region, $\mathrm{c_{pair}}=\mathrm{c_r}$; open symbols in Fig.~\ref{fig:datall_pres}. The MC simulations are performed in the canonical ensemble for these cases. The pressure is enhanced when compared to the results at bulk chemical potential. In Fig.~\ref{fig:datall_pres}(b) and (d), we show the log-linear average pressure decay as a function of separation. The exponential decays according to the Debye-H\"uckel~(DH) screening length $\kappa_r^{-1}$ are represented as red broken lines.
\begin{figure*}[t]
\includegraphics[scale=0.26]{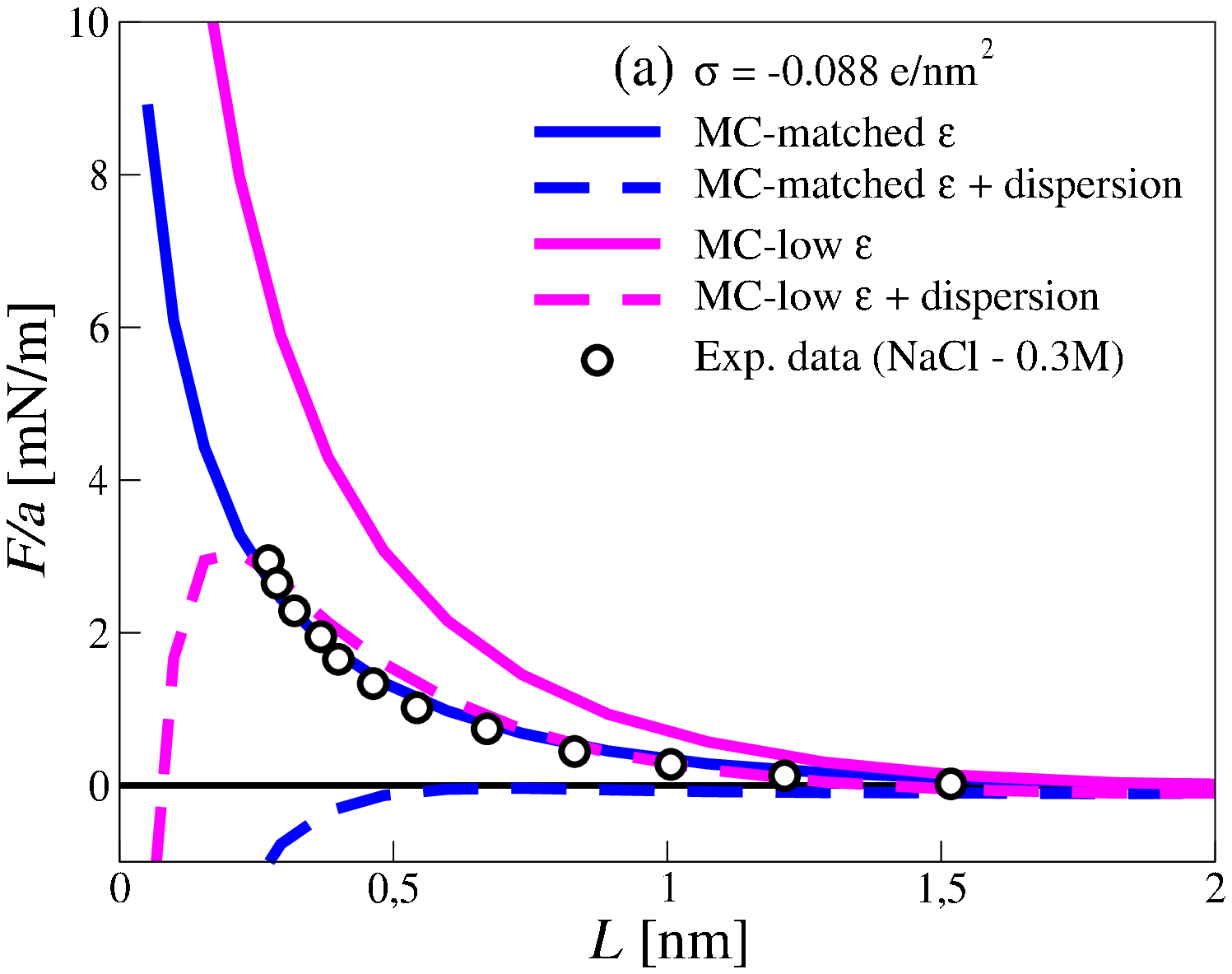}
\includegraphics[scale=0.26]{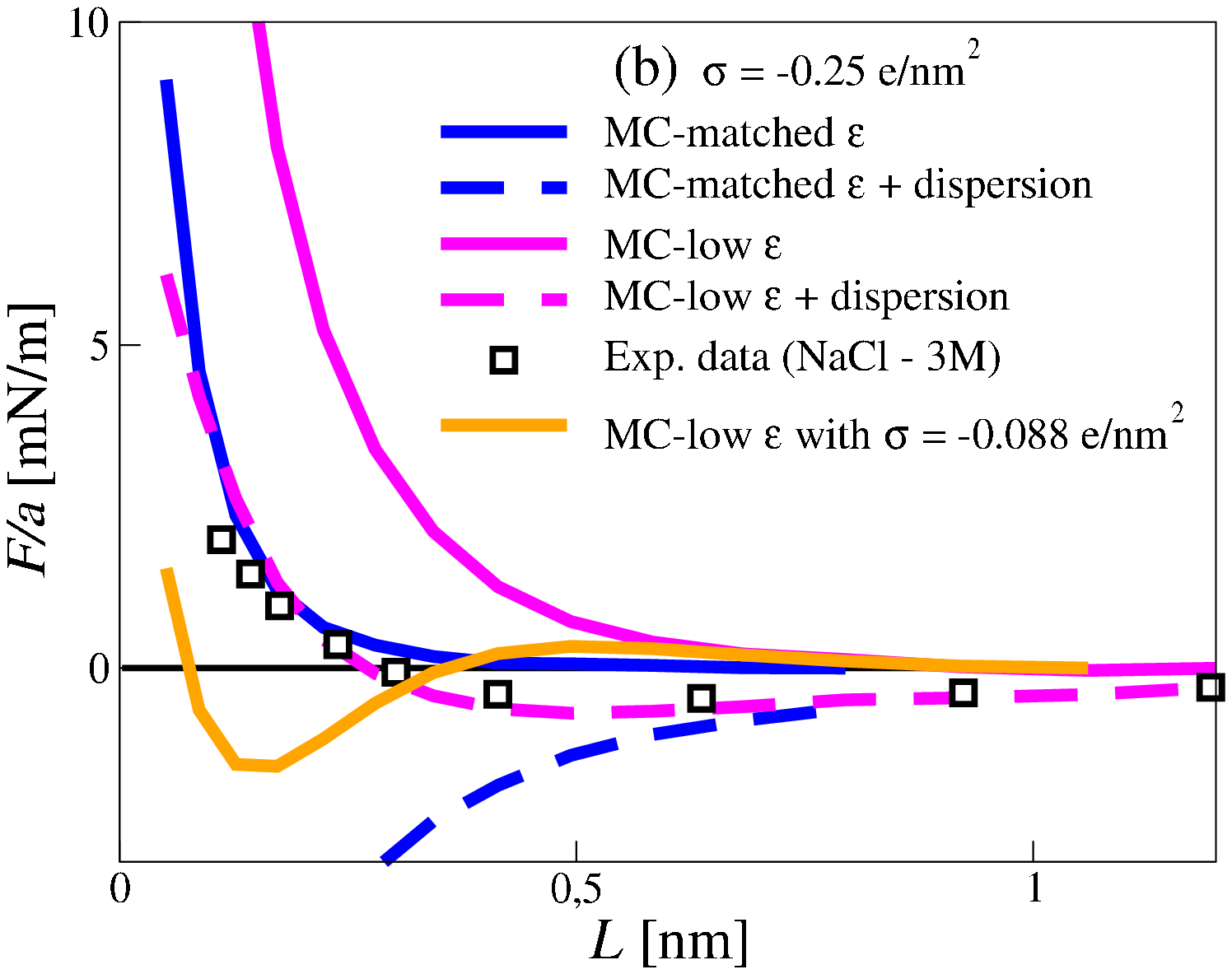}
\includegraphics[scale=0.26]{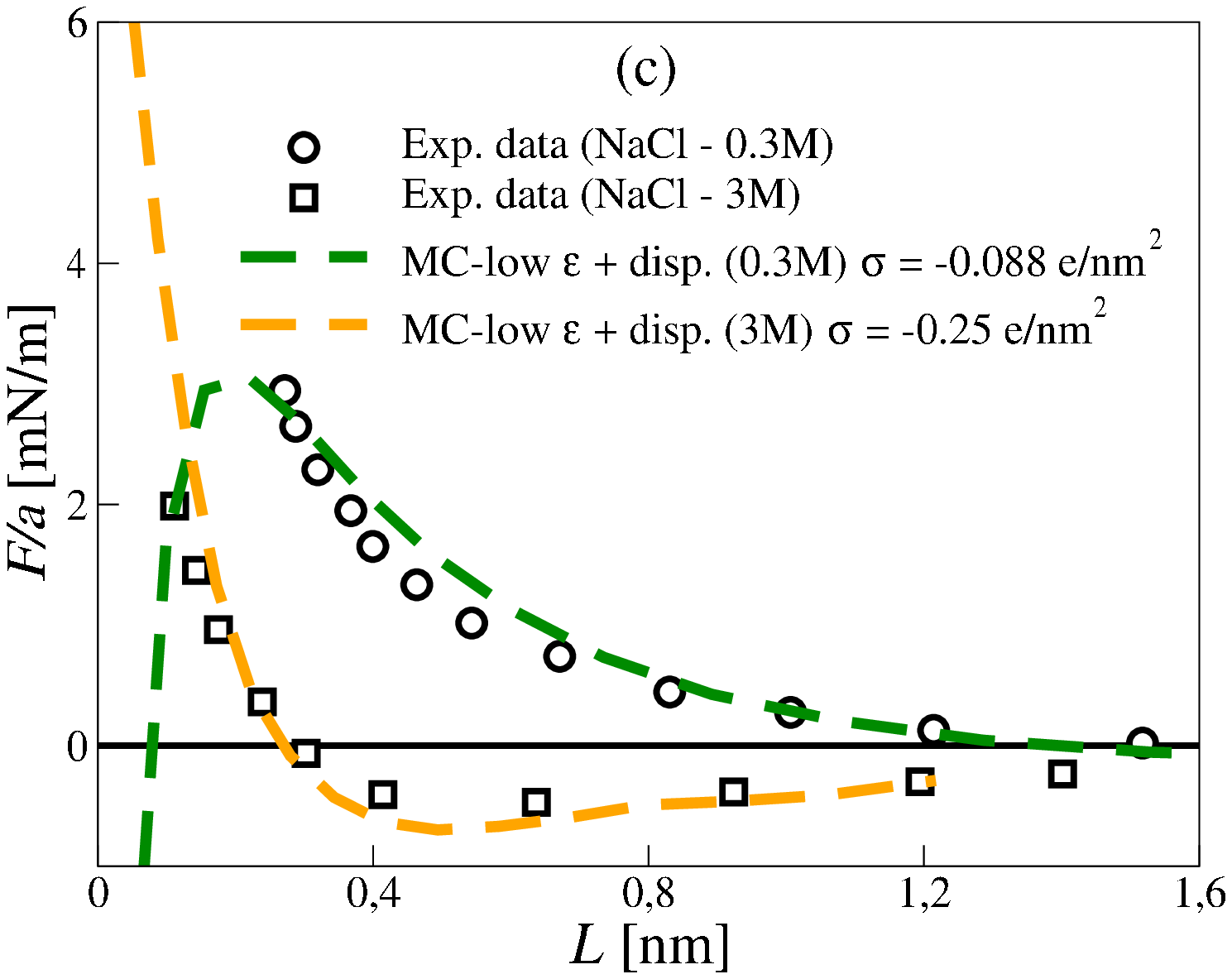}
\caption{(a) Comparison between the force obtained from MC simulations with experimental data~\cite{rene} for NaCl at $0.3$M. The charge density is fitted to $\sigma=-0.088~$e$/$nm$^2$. (b) Comparison for NaCl at $3$M. The charge density is fitted to $\sigma=-0.25~$e$/$nm$^2$. The orange curve shows MC simulation results for $\sigma=-0.088~$e$/$nm$^2$ for comparison. (c) Summary of the comparison between the force obtained from MC simulations with experimental data~\cite{rene} for NaCl at $0.3$M and $3$M. Dashed and solid lines represent the forces with and without dispersion contribution, respectively. Note that the distance $L$ is the bare surface distance from which the ion diameter $d$ is subtracted (see Fig.~\ref{fig:figsystem}). So $L=0$ corresponds to the surface contact distance in the presence of counterions.}
\label{fig:expall}
\end{figure*}

The pressure profiles shown in Fig.~\ref{fig:datall_pres}(a) and (c) can be used together with the Derjaguin procedure~\cite{derjaguin} to obtain the force between a planar and a spherical surface separated by distance $L$,
\begin{equation}
F (L) = 2\pi \mathrm{a} \int_L^{\infty}P(l) dl  \ ,
\label{eq:elec}
\end{equation}
where $\mathrm{a}$ is the radius of curvature of the spherical surface.

In Fig.~\ref{fig:expall}(a) the results are compared with SFA experimental data~\cite{rene} for $\mathrm{c_r}=0.3$M, see black circles. The solid lines represent Eq.~\eqref{eq:elec}. The magenta (called MC-low $\varepsilon$) and the blue (called MC-matched $\varepsilon$) solid curves represent the results for low-dielectric and dielectric-matched surfaces, respectively. The dashed lines represent the results obtained by addition of the dispersion attraction,
\begin{equation}
F_{dis}(L) = -\frac{\mathrm{a} A}{6(L+0.1)^2}  \ ,
\end{equation}
where $A=3\times 10^{-21} J$, as used in Ref~\cite{rene}. Note that we are not including hydration forces.
Good agreement with the experimental data is achieved for the MC-low $\varepsilon$ case, when including the dispersion attraction (magenta broken-line), by adjusting the surface charge density to $\sigma=-0.088~$e$/$nm$^2$.
The MC-matched $\varepsilon$ case (blue broken-line) with the same parameters predicts overall net attraction, which completely disagrees with experimental results.

The same comparison is performed for NaCl at a concentration $3$M in Fig.~\ref{fig:expall}(b).
The forces between a planar and a curved surface are again calculated using the Derjaguin procedure with the planar pressure profiles taken from Fig.~\ref{fig:datall_pres}(c). The solid curves in Fig.~\ref{fig:expall}(b) represent the pressure calculated using Eq.~\eqref{eq:elec}. The magenta (MC-low $\varepsilon$) and blue (MC-matched $\varepsilon$) solid lines represent the cases with low-dielectric and dielectric-matched surfaces, respectively, for the adjusted surface charge density $\sigma=-0.25~$e$/$nm$^2$. The figure shows that there is a huge difference between the two cases, showing again the importance of effects arising from dielectric properties of the surfaces. The results are compared with the SFA experimental data~\cite{rene}, black squares, in Fig.~\ref{fig:expall}(b). The MC-low $\varepsilon$ case, with the inclusion of dispersion attraction (magenta broken line), gives an almost perfect match to experimental data by adjusting the charge density to $\sigma=-0.25$e$/$nm$^2$. This higher magnitude of $\sigma$ is justified because the stronger screening at $3$M compared to $0.3$M enhances deprotonation of silanol groups, as will be discussed in detail below. Just for comparison, we plot the pressure without the dispersion contribution for the same charge density ($\sigma=-0.088$e$/$nm$^2$, orange solid line) used before for lower salt concentration. Attraction is observed even without the inclusion of dispersion interaction. This shows the importance of charge-regulation in these systems.
The dielectric-matched case for the same parameters including dispersion attraction (blue broken line) predicts a strong net attraction between the surfaces that is not supported by experiments.
In Fig.~\ref{fig:expall}(c) the comparison between the MC-low $\varepsilon$ cases (including electrostatic and dispersion contributions) and experimental data are summarized for both reservoir salt concentrations.

\begin{figure}[h]
\begin{center}
\includegraphics[scale=0.35]{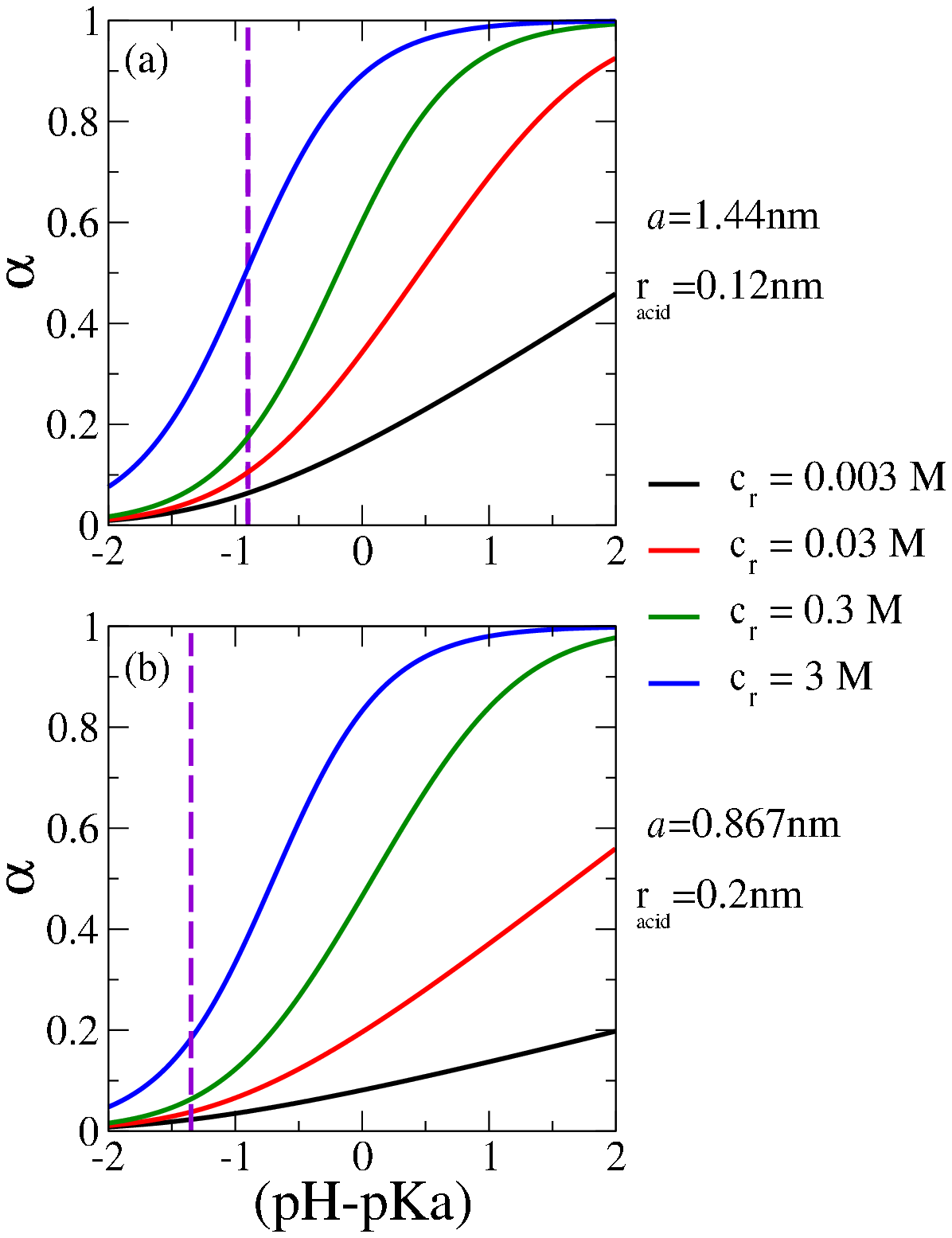}
\caption{(a) Dissociation fraction $\alpha$ as a function of $(\mathrm{pH-pKa})$ for various salt concentrations for $\mathrm{r_{acid}}=0.12$nm (fitted to reproduce for the experimental value $\mathrm{(pH-pKa)=-0.9}$, the fitted surface charge densities $\sigma=-0.088$e$/$nm$^2$ and $\sigma=-0.25$e$/$nm$^2$, vertical violet broken line) and leading to $a=1.44$nm. (b) The same but for fixed $\mathrm{r_{acid}}=0.2$nm. Here the fit results are $\mathrm{(pH-pKa)=-1.35}$ and $a=0.867$nm (violet vertical broken line).}
\label{fig:cr}
\end{center}
\end{figure}

In the following, we present a discrete charge-regulation theory that rationalizes the different fitted surface charges at low and high salt concentration. 
The discrete charge-regulation theory for a two-dimensional square lattice of dissociable surface groups leads to the equation~\cite{BOROUDJERDI2005129}
\begin{eqnarray}\label{eq:cr}
2.303(\mathrm{pH-pKa})+\frac{\mathrm{l_B} \mathrm{\kappa_r}}{2(1+\mathrm{\kappa_r r_{acid}})}=\\ \nonumber
\log{\bigg(\frac{\alpha}{1-\alpha}\bigg)+ \frac{2\pi \mathrm{l_B} \alpha}{a [\exp{(\mathrm{\kappa_r} a)-1}]}} \ ,
\end{eqnarray}
where $\alpha$ is the dissociation fraction and $a$ is the separation between dissociable surface groups. The dissociation fraction dependence on $\mathrm{(pH-pKa)}$ is shown in Fig.~\ref{fig:cr} for various parameters.
Note that  in distinction to the formula in Ref.~\cite{BOROUDJERDI2005129}, we take for the self energy of the dissociated surface group, the second term on the left side of Eq.~\eqref{eq:cr}, the Debye-H\"uckel self-energy term~\cite{bookEvans}, where $\mathrm{r_{acid}}$ denotes the radius of the acidic group. Here the self energy of the released proton does not enter since it is  included in the pH definition. The second term on the right side of Eq.~\eqref{eq:cr} accounts for the interaction between charges on a square lattice on the Debye-H\"uckel level~\cite{BOROUDJERDI2005129}.
Given a surface charge density $\sigma$ and a lattice constant $a$ the dissociation fraction follows as $\alpha=\sigma a^2$. Assuming an acidic group radius $\mathrm{r_{acid}}=0.2$nm and based on the fitted surface charge densities $\sigma=-0.088$e$/$nm$^2$ and $\sigma=-0.25$e$/$nm$^2$ for $\mathrm{c_r}=0.3$M and $3$M, respectively, we obtain by inversion of Eq.~\eqref{eq:cr} $a=0.867$nm and $(\mathrm{pH-pKa})=-1.35$. This result for $(\mathrm{pH-pKa})$ is fairly consistent with the measured $\mathrm{pH}$ in the SFA experiment~\cite{rene} of $\mathrm{pH}\approx 6$, close to the theoretical prediction~\cite{10.1021/acs.jpclett.7b02960} of $\mathrm{pH}=5.6$ due to dissolved CO$_2$, and the estimated~\cite{10.1039/c5nr05261k} $\mathrm{pKa}$ of silanol groups of $\mathrm{pKa}\approx6.9$, giving $(\mathrm{pH-pKa})=-0.9$. Also, from the value $a=0.867$nm the obtained dissociation fraction of $\alpha=0.066$ and $\alpha=0.188$ at $\mathrm{c_r}=0.3$M and $3$M differ significantly, see Fig.~\ref{fig:cr}(b), which means that charge regulation is an important effect that cannot be neglected in the analysis of experimental data. When fitting the acidic group radius to reproduce the estimated experimental difference $(\mathrm{pH-pKa})=-0.9$ we obtain $\mathbf{r_{acid}}=0.12$nm, $a=1.44~$nm and from that $\alpha=0.182$ and $0.5184$ for $\mathbf{c_r}=0.3$M and $3M$, respectively, see Fig.~\ref{fig:cr}(a).

Note that in our MC simulations we neglect the dependence of the dissociation fraction $\alpha$ on the surface separation $L$ and model the surface charges as homogeneous. In future work it will be interesting to account for discrete and distance-dependent surface charge distributions in the MC simulations, as they have been shown to lead to binding effects between surface charges and ions~\cite{MoreiraNetz2002,10.1021/la503813d} that can modify the charge distribution and the surface pressure.

\section{Conclusions}

In this work, we have investigated electrolyte-mediated interactions between charged dielectric surfaces using grand canonical Monte Carlo simulations of the primitive model in equilibrium with a monovalent salt reservoir. By combining a planar geometry with the Derjaguin approximation, we established a direct connection between our simulation results and experimental surface force apparatus (SFA) measurements.
Our findings demonstrate that the dielectric constant of the confining surfaces plays a crucial role in accurately describing the surface pressure. When the low-dielectric constant of the surfaces is accounted for, the model accurately reproduces experimental force–distance profiles using surface charge densities consistent with surface-charge regulation theory. Models neglecting the dielectric discontinuity give results that are not consistent with experiments. Particularly, the PB theory is not able to reproduce MC simulations for low-dielectric surfaces.
These findings highlight the importance of simultaneously accounting for dielectric contrast (image-charge effects), surface-charge regulation and maintaining consistent ionic chemical potentials when modeling confined electrolytes, particularly under nanoscale confinement.

\begin{acknowledgments}
RRN acknowledges support from the OFG via the IRTG 2662 project 434130070. APdS acknowledges financial support from CNPq under grant 303310/2025-1.
\end{acknowledgments}




\bibliography{ref.bib}

\end{document}